\PassOptionsToPackage{dvipsnames}{xcolor}
\documentclass[twocolumn]{aastex7}
\usepackage{hyperref}
\usepackage{amsmath}

\defcitealias{Gutermuth2009}{G09}
\defcitealias{Crompvoets2026a}{Paper~I}
\shorttitle{Filter Selection}
\shortauthors{Crompvoets et al.}

\begin{document}

\title{JWST Filter Selection for YSO Identification}

\correspondingauthor{B. L. Crompvoets}
\email{bcrompvoets@uvic.ca}

\author[0000-0001-8900-5550]{B. L. Crompvoets}
\affiliation{Department of Physics and Astronomy, University of Victoria, 3800 Finnerty Rd, Victoria, BC V8P 5C2 Canada}
\affiliation{NRC Herzberg Astronomy and Astrophysics, 5071 West Saanich Road, Victoria, BC V9E 2E7, Canada}
\email{bcrompvoets@uvic.ca}

\author[0000-0002-5779-8549]{H. Kirk}
\affiliation{Department of Physics and Astronomy, University of Victoria, 3800 Finnerty Rd, Victoria, BC V8P 5C2 Canada}
\affiliation{NRC Herzberg Astronomy and Astrophysics, 5071 West Saanich Road, Victoria, BC V9E 2E7, Canada}
\email{helenkirkastro@gmail.com}

\begin{abstract}
The breadth and depth of JWST's capabilities allow for a wide selection of science questions to be answered. The myriad filters aboard allow users to specify the exact wavelengths pertinent to their case, and yet the question remains of how to maximize the usefulness of these data to the community as a whole.
We use the Python package SHAP to explore a large dataset of YSOs, galaxies, and field stars (brown dwarfs, main sequence through asymptotic giant branch stars), to identify the eight most important filters across NIRCam and MIRI for separating all classes of objects. 
The best set of eight filters is: F162M, F182M, F360M, F410M, F1500W, F1800W, F2100W, and F2550W. Using the Python package SESHAT, we find that this filter combination provides 90\% recovery of YSOs, a 25\% improvement over using JWST-nearest wavelength/bandpass analogs to Spitzer and 2MASS filters.
For projects where eight filters are not feasible, a minimum best set of filters is F182M, F410M, F560W, and F1000W, with 86\% recovery of YSOs -- a $\sim20\%$ improvement over using the Spitzer and 2MASS analogs, albeit with a higher contamination rate.
\end{abstract}

\section{Introduction}
Cycle 5 of JWST saw nearly 3~000 proposals submitted, requesting over 100 000 hours of time, a 13:1 oversubscription rate. This telescope has the power to peer into the interiors of giant molecular clouds, to delve deep into the past of our universe towards the first few hundred million years, and to learn more about nearly every sub-field in astronomy.
The demand for time on JWST far outweighs the available time, and many meritorious proposals do not get accepted due to the sheer volume of excellent science requested from JWST. It is thus important that as much science as possible be achieved from the proposals that do get accepted. Ideally, each observation can be used for the primary science goal of the proposal, as well as provide additional archival benefits \citep[e.g., COSMOS-Web data were meant for cosmological studies but were used by][to search for low-metallicity brown dwarfs in the halo of the Milk Way]{Chenbd2025}. 

In \citet[][hereafter \citetalias{Crompvoets2026a}]{Crompvoets2026a}, we developed a tool for identifying field stars, galaxies, brown dwarfs, white dwarfs, and young stellar objects (YSOs) from any JWST photometric table using NIRCam or MIRI data, with the most accurate classifications of YSOs requiring mid-infrared data. This tool is called SESHAT (Stellar Evolutionary Stage Heuristic Assessment Tool), and is available publicly for pip install\footnote{\url{https://pypi.org/project/seshat-classifier/}} or can be built from the GitHub\footnote{\url{http://github.com/bcrompvoets/seshat}} or Zenodo\footnote{\doi{10.5281/zenodo.18705173}} repositories. SESHAT uses the XGBoost machine learning algorithm to identify, at runtime, what the optimal decisions are to separate out the five different classes, given the filters available in the observations. 
SESHAT is also fully built to test random filter selections for proposals, please see the code documentation for details on how to perform these tests.
We take advantage of this latter use, using the same data and XGBoost algorithm, but now we use SHAP \citep[SHapley Additive exPlanations;][]{Lundberg2017} to explain exactly how every possible color (i.e., the difference, in magnitudes, between the flux measured in two different filters)
impacts the probability of an object being assigned to one class or another. 

Explainable AI has followed the surge of machine learning across all disciplines, as researchers aim to understand what is happening inside the black box. Machine learning, in general, has been expediting the processing and analysis of large datasets, and yet understanding precisely why, and what decisions the model may be making, is often integral to gaining a deeper scientific understanding of the objects we are observing. SHAP is a method by which the most influential features of a model are identified, as well as identifying redundant features. This method, then, allows one to open the black box to see how each feature quantitatively influences the final output of the machine learning model.

The primary goal of the SESHAT tool is to provide probabilities of object classification for a photometric catalog of JWST data. The secondary goal, upon which this paper is focused, is to validate filter selection for Webb proposals. The natural follow-up to this goal is to determine which filters are the best for distinguishing between populations. We can make several simplifying assumptions to determine the order of magnitude of the number of cases one would have to test to perform a brute force approach. Assuming a proposal will use eight filters evenly split between NIRCam and MIRI, and that the observational set up takes advantage of the ability of NIRCam to image in a short and long wavelength channel at once, the total collection of 29 medium and wide filters across the two instruments leads to 374~220 possible combinations of filters. 
A brute force method can be applied to determine the best possible set of filters, however this method is partial to the slight inconsistencies caused by random number generation that mediates the underlying XGBoost model and training set selection, and also lacks the finesse and scientific consideration of a more concentrated approach.

In this paper, we determine what colors provide both the most influential and unique information for the classification of all objects, with an emphasis on YSO selection. YSOs are among the most difficult objects to obtain a complete and pure sample from large surveys, as their spectra vary widely depending primarily on age and accretion, with significant impact from cloud composition, depth within the cloud, inclination, and mass \citep{Richardson2024}. This variation can cause YSOs to appear similar to galaxies in color-magnitude diagrams \citep[e.g.,][]{Stern2005,Gutermuth2008}, but galaxy spectra themselves also have significant variation due primarily to star formation histories, active galactic nuclei, and redshift \citep[e.g.,][]{Burgarella2005}. As such, YSO population studies can be impacted by ever-present background galaxy interlopers, and it is important to choose observations such that these populations can be separated as cleanly as possible. 

This paper is split into the following sections. First, we provide an overview of the data used for this work (\S~\ref{sec:data}). Next, we review the methods of determining the most important filters using SHAP (\S \ref{sec:import_color}).
In Section \ref{sec:discuss}, we further discuss the scientific merit of the filters determined in Section~\ref{sec:import_color}, and perform an examination of the increased performance using the determined best filters, compared to a selection comparable in bandpass to those aboard 2MASS and Spitzer.  We also determine a minimum set of best filters, and compare these to the Spitzer and 2MASS analogs.
Finally, we end with our conclusions in Section \ref{sec:concl}.

\section{Data}\label{sec:data}

We utilize the same entirely synthetic dataset as the training data described in detail in \citetalias{Crompvoets2026a}. Here, we reiterate in brief the major influential points of this dataset.
It is composed of synthetic JWST photometry of models of brown dwarfs \citep{Phillips2020}, white dwarfs \citep{Blouin2018}, field stars \citep[main sequence through AGB; PARSEC; ][]{Bressan2012,Nguyen2022}, galaxies \citep[CIGALE][]{Boquien2019}, and YSOs \citep{Richardson2024}.
Some of these models are available only as spectral energy distributions. In these cases, we convolve the spectra with the photon response function from each filter aboard JWST to get the Vega magnitude of the object. With these, we then apply several realistic effects, to make the synthetic dataset approximate a real-world dataset.

When possible, the model selection was chosen to reproduce observed population distributions. The galaxy models are chosen to match the distribution of galaxies from the SMILES/JADES surveys \citep{SMILESRieke2024,SMILESAlberts2024,Eisenstein2026}. Similarly, YSOs are selected from the total \citet{Richardson2024} models, which correct for the inconsistencies present in previous iterations \citep{Robitaille2006,Robitaille2007,Robitaille2017}. This model distribution is sampled using fits to well-defined YSOs from Spitzer data over a range of regions from the SESNA catalogs (Gutermuth et al. in prep). The white dwarf models were created to reproduce the spectra of the nearest 300 white dwarfs \cite{Blouin2018}. Finally, the field star PARSEC models \citep{Bressan2012} were sampled using a range of metallicity and age requirements similar to the distributions found in the Milky Way. These models were then uniformly sampled based on evolutionary stage to ensure less common but more complicated stages (such as asymptotic giant branch stars) were learned.

Extinction, or reddening, of light caused by dust within a star-forming cloud is applied based on two probability distributions. First, the density of the cloud is modeled as a log normal distribution \citep[as in][]{Kainulainen2009}. Second, the probability of an object being embedded, in front of, or behind the cloud is determined on a class by class basis. YSOs are embedded within the cloud, galaxies are behind, and field stars are split to be either in front of or behind the cloud. Finally, dwarfs are considered to be all in front of the cloud, as they are typically too faint to be observed with JWST behind a cloud outside of 500 pc, while nearby clouds have too small a field of view for their presence to be likely.

Next, contamination from polycyclic aromatic hydrocarbons (PAHs) must be taken into account, as their presence within molecular clouds can lead to artificial changes to an object's SED. Their possible affect is accounted for by adapting the models of \citet{Pilleri2012} to the observations of  \citet{Foschino2019}. In this case, we create many synthetic models of PAHs by combining varying amounts of the four main species of PAH molecules, based on the observations of \citet{Foschino2019}. The same process of converting the original SEDs to magnitudes is followed in this case. For the random subset of objects that have PAH contamination (i.e., a subset drawn from all objects behind or within the cloud), a random amount of the extinction already determined for that object is applied, the PAH signal is added, and then the remaining extinction is added. This approach takes into account the PAH signal being embedded within the cloud, and not at the surface of the object.

Finally, there are three key differences between the dataset used in this work and that applied in \citetalias{Crompvoets2026a}. First, we do not include white dwarf models in this analysis. They are well constrained in color-color space \citepalias[see, e.g., Figure 4 in ][]{Crompvoets2026a}, and of minor applicability to YSO studies. Second, we here calculate the noise from a uniform distribution between 0.001 and 0.15 Vega mag\footnote{Having either a low noise basis of only 0.001 mag or a high noise basis of 0.15 mag produced largely the same final results as those presented here. Thus, we keep a variation to approximate real data better.}, 
rather than generating the noise level from real data that would normally be given to SESHAT when classifying a real dataset. This noise is applied to the synthetic data following the format of SESHAT, where the noise value is used as the standard deviation of a Gaussian with mean 0, from which a new value is pulled, and this new value is added to the original data. This process is repeated for each band, leading to a noisier and thus more observationally realistic SED than the original. Lastly, we also assume a constant limiting magnitude of 24 mag, and a saturating magnitude of 14 mag for every filter, an intentionally simplistic case to set all filters on the same playing field. The exact limiting and saturating magnitudes of observations are dependent entirely upon observational setup. The limiting and saturating magnitudes are used to place null values into the data in a manner consistent with observational biases. To do this, the magnitude of all sources are scaled such that they fall generally within the observable flux range. If the flux of a source passes beyond the established limiting/saturating magnitudes, the magnitude in that band is set to null.
Hence, field stars are more likely to have null values at longer wavelengths while YSOs are more likely to have null values at shorter wavelengths, i.e., the dimmest sections of their spectra.

In all cases, we never use flux values directly. Instead, the color data are used as a way of avoiding bias induced by having populations of objects at different and ambiguous distances. Thus, the algorithm is only fed distance-independent data. We also restrict the data away from narrow-band data, and instead concentrate on medium- and wide-band data, due to inconsistencies in the availability of emission lines from the synthetic models used.

\section{Most Important Colors}\label{sec:import_color}
\subsection{SHAP}

There are 465 possible unique colors from the 29 medium- and wide-band filters aboard JWST. To assess which of these colors are the most important, we make use of the Python package SHAP \citep{Lundberg2017}, in combination with the XGBoost framework of SESHAT \citepalias{Crompvoets2026a}.

The SHAP package is based on Shapley values, which themselves come from game theory, and are used to explain how different players influence the expected outcome of a game \citep{Shapley1951}. In our case, each player is a specific color, e.g., F162M-F182M, and the game is determining the final classification.
SHAP determines not only the impact of having that color present or not present on the accuracy of the machine learning algorithm, i.e., the impact of that player's presence on the outcome of the game, but also the influence that color has when it is paired, or in a group, with any other color or set of colors, i.e., how well that player interacts with specific other players in the game.
The total Shapley value is the sum of the marginal contributions of the player given all possible coalitions of players in the game. In the case of our data, this value is different for every row of synthetic object photometry (the data itself), and for every possible classification (YSO, field star, etc.). The final Shapley value for a given classification output can be positive or negative, depending on whether that color pushes an object towards or away from being classified as a member of that class.

Shapley values are also the only mathematically proven metric for determining the influence of a player in the game (i.e., the color to the final probability of a model) that follows the four axioms of fairness: efficiency, symmetry, null player, and additivity \citep{Shapley1951}. Efficiency refers to the idea that the value assigned to each player sums to the model output value. In a probability example, this means that the final probability is split over every color, where some colors can have negative impact on the probability, making that classification less likely, while others can have positive impact, making that classification more likely. Note that if two players contribute the same amount in every permutation of players, symmetry requires that they have the same Shapley value. Further, the null player axiom requires that if a player contributes nothing in any permutation, they get a Shapley value of zero. Finally, the additivity axiom is important for ensemble methods, and requires that the final Shapley value over all machine learning models in the ensemble is equal to the sum of the Shapley values over individual machine learning models.

Thus, SHAP not only determines the true weight of each color in the algorithm, but also determines which other colors provide influence in the same way, and which colors have distinctive influences on the outcome of the algorithm \citep{Lundberg2019}. The \texttt{feature\_importances} method from XGBoost, for comparison, generally measures the gain, or improvement in predictive power, that occurs when a certain color is used. Other metrics for importance can be used with XGBoost, such as weight (how many times a color is used to split the tree), and cover (an estimate of the number of training points that pass through splits that use that color). Gain, however, is the most common metric used    \citep{XGBOOSTDocs}. As XGBoost is a series of trees, these metrics can vary widely from tree to tree, as well as narrowly with random number seed generation. Thus, Shapley values are both more rigorous and more informative.

\subsubsection{Most Distinctive and Important Colors}
 
\begin{figure*}[t]
    \centering
    \includegraphics[width=\linewidth]{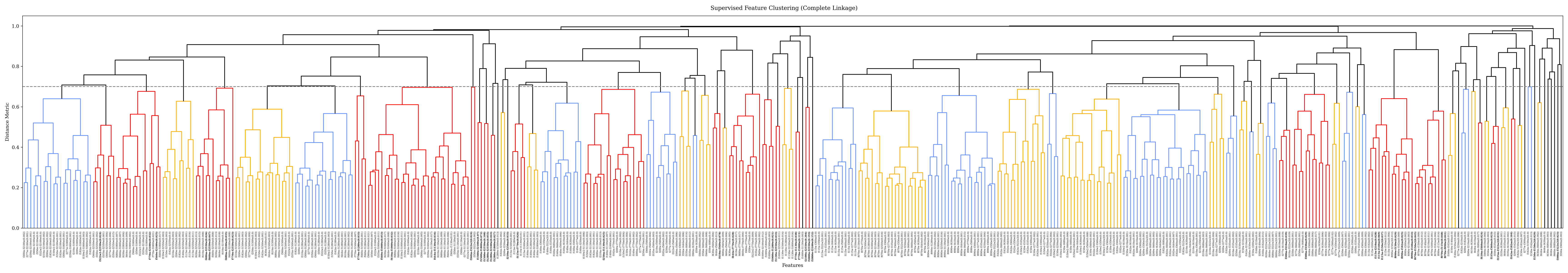}
    \caption{The clustered dendogram of all 465 colors possible from the all filters (excluding narrow-band filters) aboard JWST. The alternating color scheme depicts families of clustered photometric colors, with a threshold of 0.7 to separate families.  
    Families which contain one or more leaf with a median Shapley value in the top 10th percentile of all Shapley values in the tree are colored red.  Families not containing such a leaf are colored blue or yellow.  A quick visual inspection shows that the top 10th percentile leaves lie in families that are themselves well spread out (i.e., red clusters throughout the dendogram). 
    The most important photometric colors are in bold. This figure is available as an interactive figure in the online journal for closer inspection.}
    \label{fig:big_dendo}
\end{figure*}

To obtain a range of colors that maximize the potential scientific impact while minimizing redundancy, we make use of two features of SHAP: the Shapley values themselves are used to assign importance, while the clustering algorithms used in SHAP are used to eliminate redundancy and establish the most distinctive colors.

We cluster all 465 colors using the \texttt{shap.utils.hclust} algorithm with the \texttt{xgboost\_distances\_r2} distance metric. This metric computes the predictions of a standard XGBoost algorithm which is fed a single color \textit{i} that is attempting to predict the target classification \textit{Y}, and then does the same computation for color \textit{j}. The $R^2$ value is a comparison of how exact the match is between the predictions of color \textit{i} and color \textit{j}, over the full sample of objects that are being classified. A value of $R^2=1$ means that $\mathrm{preds}_i = \mathrm{preds}_j$, and thus the two colors are redundant and provide identical information to the classifier. The distance is computed as $1-R^2$, and thus a larger distance means a color that provides different information to the classifier. The distance metric is thus an $N\times N$ matrix, where $N$ is the number of colors, with each row in the matrix depicting the $1 - R^2$ match in predicted class between each set of colors.

We create families of clusters for all 465 colors using \texttt{scipy.utils.clust.dendogram} with a distance threshold of 0.7 to separate the families. 
This threshold implies that all of the family members in each of the resulting 70 families share 30\% or more of their final predictions with each other. Although this threshold is arbitrary, we test with a threshold of 0.5 and 0.9 and find largely similar results. The dendogram is shown in Figure~\ref{fig:big_dendo}, with the division between families shown by an alternating yellow-blue color scheme.
The horizontal dashed line shows where the cut of 0.7 is applied. We highlight in red the families that have at least one leaf with a median Shapley value, across all classes, that is higher than 90\% of the Shapley values across the tree. This dendogram serves to show that the most important families are well-separated. Further, it motivates the need to take only the most important color from each family, to eliminate redundancy amongst the most important color.

Clustering the colors only reveals the redundancy between colors. While this is important to eliminate colors that provide the same information, it does not on its own specify the usefulness of these data for distinguishing classes. To determine the most important colors, we use the Shapley values themselves. To acquire these, we used the \texttt{shap.TreeExplainer} function in combination with the XGBoost algorithm used in SESHAT. The TreeExplainer function is an adapted method for calculating Shapley values as output by trees. Shapley values, in their original mathematical form, become computationally expensive extremely quickly. The TreeExplainer method takes advantage of the tree-like structure of XGBoost and its native ability to handle missing values to compute the true Shapley values in a computationally efficient manner \citep{Lundberg2019}. 

Once the importance of each color has been determined, we generate Table~\ref{tab:bestcolors}, a list of the most important and distinct colors. To generate this list, we take the most important color, as determined by its Shapley value, from each cluster family, thereby requiring that each color selected contributes different and complimentary information to the final classification. Some of these colors contribute very little, having very low Shapley values, thereby indicating that although they provide unique information, that information is not useful for classification.

By splitting the colors into families, we effectively sort out the colors that are best at identifying certain subsets of the data. For instance, the F162M-F182M color is adept at identifying the brown dwarf class (57\% of the brown dwarfs and 82\% of the field stars are identified when only this color is used as training), while the F2100W-F2550W color alone is able to recover 96\% of the field stars, 49\% of the YSOs and 44\% of the galaxies, though \textit{none} of the brown dwarfs. By choosing the colors that are distinct yet important, a more robust color space is built where every filter choice brings important and unique information.

\startlongtable
\begin{deluxetable*}{ccc}
    \tablecaption{Most important and distinct colors, along with which cluster they originate from. The greater the difference between cluster numbers, the more distinct the colors are.
    \label{tab:bestcolors}}
\tablehead{\colhead{Most Important and Distinct}& \colhead{SHAP Value} & \colhead{Cluster}}
    \startdata
    f2100w-f2550w & 0.204171 & 33 \\
f1800w-f2100w & 0.152172 & 34 \\
f770w-f1000w & 0.111205 & 31 \\
f1500w-f2550w & 0.107822 & 12 \\
f162m-f182m & 0.103695 & 64 \\
f410m-f560w & 0.077994 & 25 \\
f1500w-f1800w & 0.072165 & 11 \\
f115w-f140m & 0.069048 & 54 \\
f560w-f1000w & 0.052945 & 9 \\
f070w-f115w & 0.047738 & 55 \\
f460m-f2550w & 0.046545 & 5 \\
f1280w-f2100w & 0.042878 & 13 \\
f300m-f410m & 0.039160 & 48 \\
f1130w-f2550w & 0.033429 & 29 \\
f770w-f1280w & 0.032970 & 8 \\
f210m-f250m & 0.032930 & 16 \\
f770w-f2100w & 0.031746 & 3 \\
f335m-f322w2 & 0.030537 & 62 \\
f300m-f430m & 0.029415 & 49 \\
f150w-f150w2 & 0.028815 & 68 \\
f444w-f770w & 0.028231 & 27 \\
f115w-f770w & 0.025528 & 17 \\
f250m-f1130w & 0.025277 & 20 \\
f360m-f322w2 & 0.024490 & 10 \\
f410m-f460m & 0.024489 & 60 \\
f322w2-f2550w & 0.024448 & 2 \\
f300m-f322w2 & 0.023290 & 70 \\
f1000w-f1280w & 0.021497 & 28 \\
f277w-f360m & 0.019573 & 50 \\
f1130w-f1800w & 0.016434 & 30 \\
f115w-f1800w & 0.016132 & 4 \\
f090w-f2550w & 0.015717 & 37 \\
f070w-f2550w & 0.015643 & 36 \\
f140m-f182m & 0.014865 & 46 \\
f335m-f480m & 0.013625 & 22 \\
f140m-f1500w & 0.013380 & 18 \\
f1280w-f1500w & 0.013320 & 14 \\
f150w-f162m & 0.013171 & 67 \\
f444w-f335m & 0.011142 & 63 \\
f162m-f250m & 0.010635 & 39 \\
f140m-f162m & 0.010567 & 56 \\
f430m-f1500w & 0.010324 & 6 \\
f480m-f560w & 0.009383 & 26 \\
f300m-f360m & 0.008903 & 53 \\
f360m-f480m & 0.008433 & 24 \\
f444w-f460m & 0.007955 & 69 \\
f150w2-f560w & 0.007509 & 40 \\
f480m-f322w2 & 0.007440 & 47 \\
f182m-f444w & 0.007368 & 41 \\
f150w-f182m & 0.006651 & 65 \\
f250m-f360m & 0.006555 & 51 \\
f277w-f250m & 0.006246 & 57 \\
f300m-f560w & 0.006083 & 21 \\
f140m-f560w & 0.005935 & 19 \\
f277w-f335m & 0.005884 & 52 \\
f115w-f250m & 0.004554 & 35 \\
f430m-f1280w & 0.004547 & 7 \\
f210m-f300m & 0.004500 & 42 \\
f200w-f250m & 0.003675 & 15 \\
f360m-f410m & 0.003573 & 61 \\
f150w2-f1800w & 0.002956 & 1 \\
f1000w-f1130w & 0.002902 & 32 \\
f200w-f210m & 0.002381 & 58 \\
f210m-f335m & 0.002170 & 43 \\
f162m-f460m & 0.002031 & 38 \\
f150w-f200w & 0.001621 & 45 \\
f210m-f150w2 & 0.001521 & 44 \\
f360m-f430m & 0.000804 & 23 \\
f277w-f300m & 0.000083 & 66 \\
f410m-f430m & 0.000000 & 59 \\
    \enddata
\end{deluxetable*}
\subsubsection{Best Filters}

To determine the best filters from this list of most important and distinct colors, we make two sub-lists. For the first list, we order the list from Table~\ref{tab:bestcolors} by importance, separating the colors into filters, and then taking the first ten unique filters. For the second list, we take the ten most common filters from the Table~\ref{tab:bestcolors}. This step is done to ensure the filters that are commonly found to contribute to both unique and important colors are considered fully. These two lists are shown in Table~\ref{tab:bestfilters-1}. The lists are then combined and the union of the two are taken, resulting in a total of 13 filters: F162M, F182M, F250M, F300M, F360M, F410M, F560W, F770W, F1000W, F1500W, F1800W, F2100W, and F2550W. We exclude the F300M filter from further consideration, however, due to significant absorption by ices \citep[e.g.,][]{Ginsburg2025} that are not well modeled here.

\begin{deluxetable}{cc|cc}
    \tablecaption{Most important and common filters from the set of most important and distinct colors, Table~\ref{tab:bestcolors}.
    \label{tab:bestfilters-1}}
\tablehead{\colhead{Most Important}& \colhead{SHAP Value} & \colhead{Most Common}& \colhead{Count}}
    \startdata
    f2550w & 0.204171 & f2550w & 7 \\
    f2100w & 0.204171 & f300m & 7 \\
    f1800w & 0.152172 & f250m & 7 \\
    f770w & 0.111205 & f360m & 7 \\
    f1000w & 0.111205 & f560w & 6 \\
    f1500w & 0.107822 & f1800w & 5 \\
    f162m & 0.103695 & f770w & 5 \\
    f182m & 0.103695 & f1500w & 5 \\
    f560w & 0.077994 & f162m & 5 \\
    f410m & 0.077994 & f410m & 5 \\
    \enddata
\end{deluxetable}

To finalize a list of 8 filters, we divide the filter subset into three groups: MIRI filters (F560W, F770W, F1000W, F1500W, F1800W, F2100W, and F2550W) from which we will choose four, NIRCam short wavelength filters (F162M, F182M), from which we will choose two, and NIRCam long wavelength filters (F250M, F360M, and F410M) from which we will again choose two. This step is done to have an equal number of MIRI and NIRCam bands, as well as an equal number of short and long wavelength channels in NIRCam, where the division is based on the instrumental setup of NIRCam.

We verify this list by performing a brute force approach, evaluating the performance of every possible combination of eight filters (374~220 combinations from the 29 filters) with SESHAT. We thus ran the full set on the Digital Research Alliance of Canada Fir cluster with 120 cores in ten batches for roughly 12 hours per batch. 
We ordered the results by the average recall across the YSO, galaxy, and brown dwarf classes, as these are the most difficult classes to distinguish from each other, depending on the filter choices. We then reviewed the filter combinations with average recall ranking in the top 0.1\% of all runs. At this level, the average recall across all classes for each run was within half a percentage point of the mean of all average recalls of all runs in this top 0.1\%, rendering their performance virtually identical. Our filter choices occur several times in this top 0.1\%.
We hence chose the top ranking filter choice that also matched our set of criteria from SHAP, and found the top filter choices to be:
F162M, F182M, F360M, F410M, F1500W, F1800W, F2100W, and F2550W.

\section{Discussion}\label{sec:discuss}

\subsection{Scientific Importance}


Each of the eight filters we determined have their own scientific merit. We briefly summarize some of the key contributions here.

\subsubsection{Ionized gas}
F162M, F182M, and F410M all provide the appropriate bandpass to sample the continuum for subtraction from narrow-band data of FeII (F164N), Pa$\alpha$ (F187N), and Br$\alpha$ (F405N), respectively. The FeII line is useful for tracing shocked material, and thus outflows \citep[e.g.,][]{Crowe2024}. The Pa$\alpha$ line is useful for detecting ionized gas, and can be used in conjunction with Br$\beta$ line to measure the accretion rates of pre-main-sequence stars \citep{Rogers2024}, or with Br$\alpha$ to determine the amount of reddening along the line of sight \citep{Budaiev2025}.

\subsubsection{Ices}
Most filters beyond 2.5 $\mu$m experience some level of absorption by ices, dependent on gas temperature and column density of ice, the latter of which in turn varies non-linearly with total gas density in the cloud \citep[e.g.,][]{Hudson2019,Gerakines2022}. These include the long NIRCam wavelength filters as well as the MIRI filters, with absorption from H$_2$O, CH$_3$OH, CO$_2$, NH$_3$, HCN, CH$_3$C$_3$N, and CH$_3$CH$_2$CN \citep{Ginsburg2025}. With enough photometric data, the composition of the ices within a cloud can be determined and can be further used to determine the column density of a cloud \citep{Ginsburg2025}. If one wishes to avoid ices, the filter F300M in particular should be avoided, as its wavelengths are heavily absorbed by water ice molecules. We refer the reader to Table 1 and Appendix I of \citet{Ginsburg2025}, where they evaluate the impact on the observed flux in each JWST band from simulated data. In general, these impacts can range from negligible, to over 1 Vega mag in absorption.

\subsubsection{PAHs}

Our training set includes a subset of models whose fluxes across wavelengths have been ``contaminated'' by intervening signals from PAH species. The JWST bands most impacted by these PAHs are F335M, F770W, F1130W, and F1280W. Of these, F770W has risen as both an important and common filter necessary for distinguishing between different classes. F770W, and it's analogous filter IRAC4 onboard Spitzer, are commonly used to measure the distribution of PAH emission across a star forming region (or galaxy) and extrapolate this measurement to approximate the density of gas present \citep[e.g.,][]{Povich2007,Rahman2010,Bazzi2026}. 

We review the importance of our choices on the inclusion of contamination by PAH emission by excluding all objects that have a PAH signal in our training set, and re-determining the best filters. Overall, the filter choices remain similar, including with F770W remaining important and common, and F1130W and F1280W remaining unimportant. F335M, conversely, rises in importance when PAH impacts are ignored. Given the likelihood of PAH contamination in star forming regions, we remain focused on the set that accounts for the presence of PAHs in molecular clouds.

\subsubsection{Degeneracy Elimination}
YSOs are a particularly finicky class of objects due to their varied spectra. In order to constrain the evolutionary stage of a YSO, at least one mid-IR datapoint near 20 $\mu$m is needed. These data are supplied by any of F1800W, F2100W, and F2550W. By increasing the number of SED points deep in the mid-IR, the degeneracy between models is further eliminated \citep[e.g.,][]{Robitaille2006,Robitaille2017,Richardson2024}.

\subsection{Obtaining Classifications}

Spitzer-analog filters are an accessible choice for YSO studies, as color cuts defined in the era of Spitzer \citep[see, e.g.,][]{Gutermuth2008, Gutermuth2009}, have been well tested and are readily available. Changing to a new set of filters consequently requires a new set of color cuts to identify the different populations of objects. 

In \citetalias{Crompvoets2026a}, we developed and released SESHAT, a tool capable of taking any set of medium or wide JWST filters and returning a set of probabilities that each object observed belongs to the families of brown dwarfs, white dwarfs, field stars, galaxies, or YSOs. The major caveat of SESHAT was that it required mid-infrared (MIR) data to identify YSOs to high recall. The filters we suggest include several MIR filters, including two near 20 microns, the point in an SED that is best able to break the degeneracy between YSOs and galaxies, as well as constrain the evolutionary class of the YSO.

\begin{figure}
    \centering
    \includegraphics[width=\linewidth]{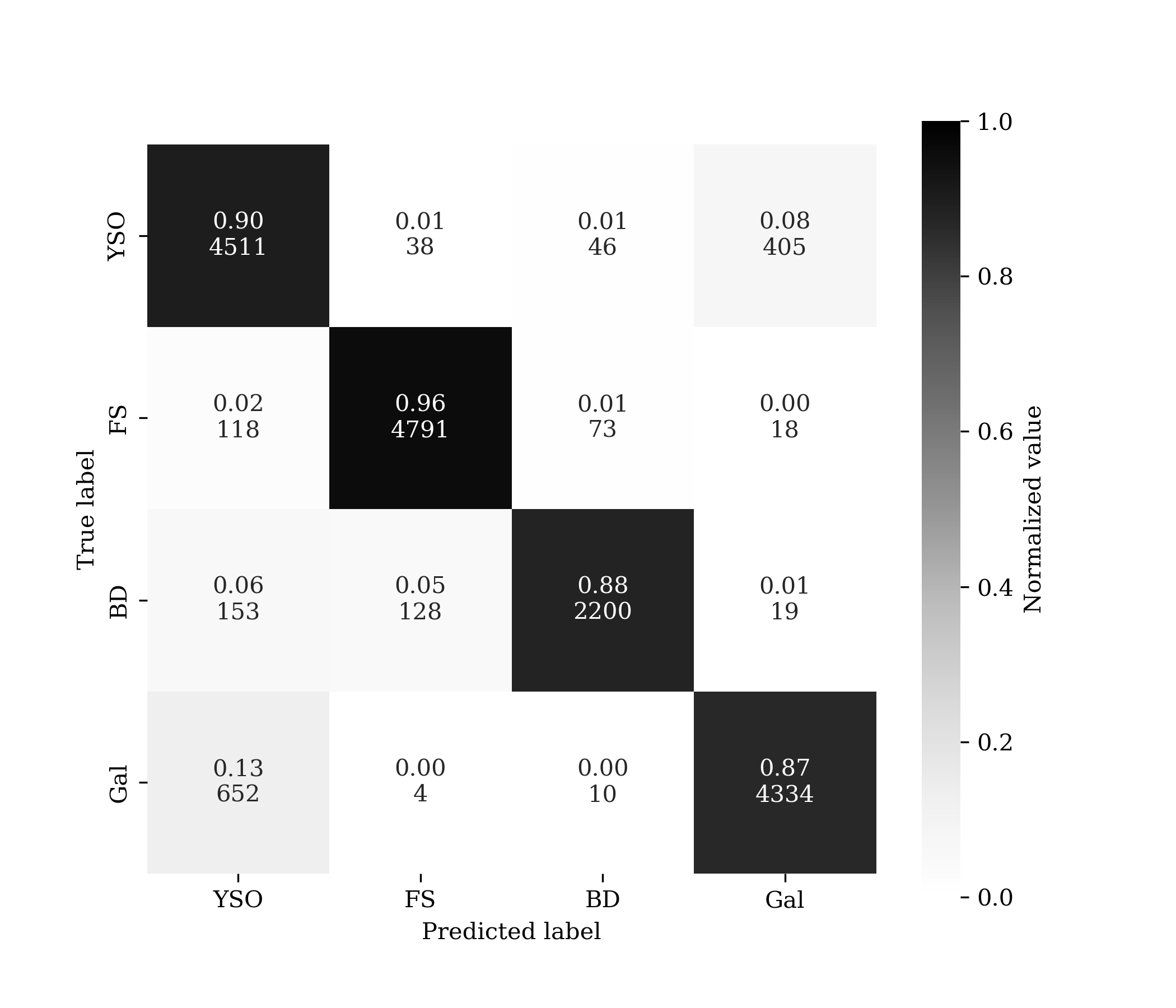}
    \caption{The confusion matrix for the set of best filters: F162M, F182M, F360M, F410M, F1500W, F1800W, F2100W, F2550W.}
    \label{fig:best-filt-seshat}
\end{figure}

\begin{figure}
    \centering
    \includegraphics[width=\linewidth]{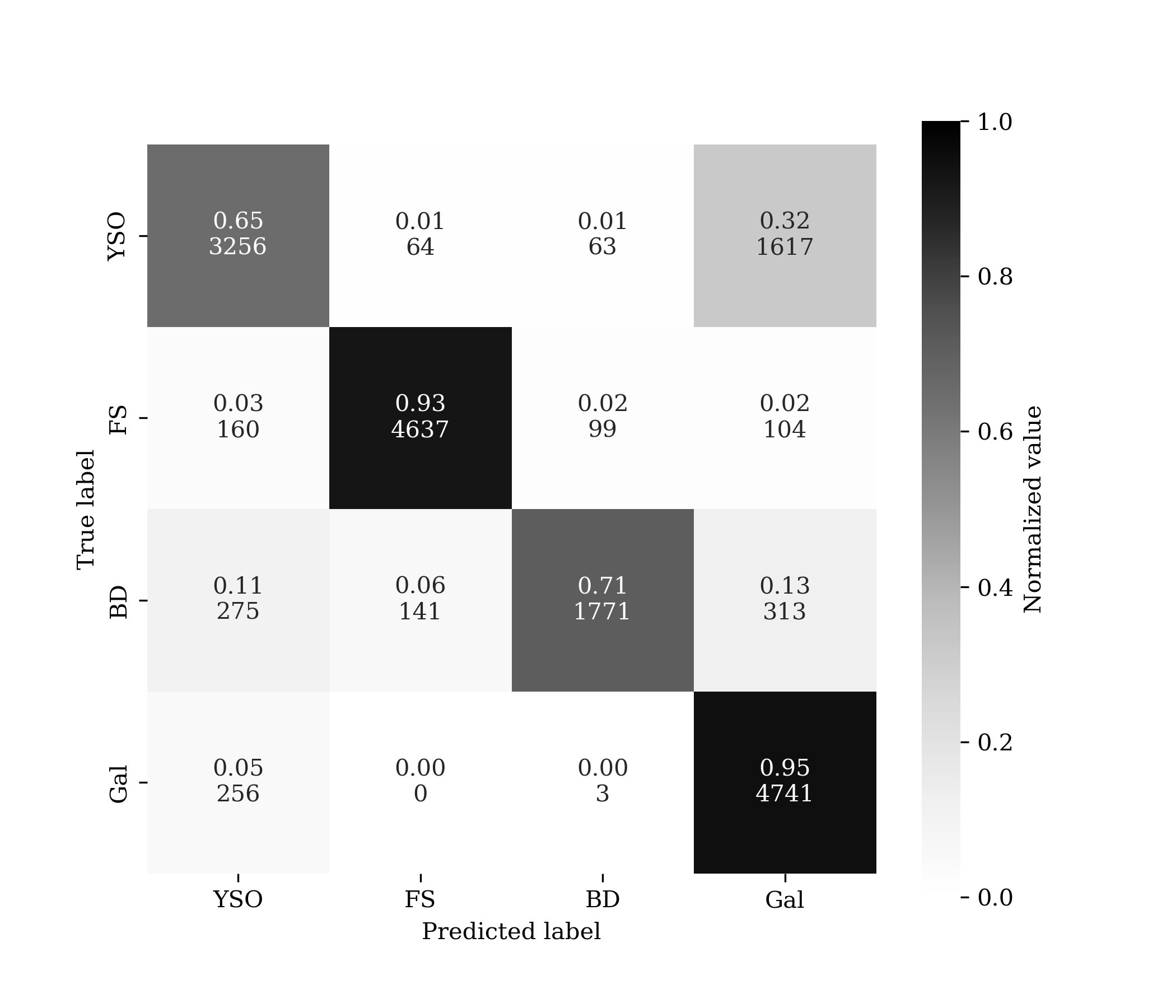}
    \caption{The confusion matrix for the eight filter set analogous to 2MASS and Spitzer: F115W (J), F162M (H), F210M (Ks), F356W (IRAC1), F444W (IRAC2), F560W (IRAC3), F770W (IRAC4), and F2550W (MIPS1).}
    \label{fig:spitz-analog-seshat}
\end{figure}

Testing SESHAT with our range of best filters, we get an overall accuracy of 91\%, with performance of each class shown in Figure~\ref{fig:best-filt-seshat}. We also run the same test on filters most similar in wavelength covereage to the Spitzer and 2MASS filters: F115W (J), F162M (H), F210M (Ks), F356W (IRAC1), F444W (IRAC2), F560W (IRAC3), F770W (IRAC4), and F2550W (MIPS1). With these filters, the overall accuracy is 82\%, while the performance of each class is shown in Figure~\ref{fig:spitz-analog-seshat}.

By using our set of best filters, we recover an additional 25\% of the YSOs, at a cost of an additional 7\% of galaxies being misclassified as YSOs. Namely, we greatly increase the completeness of the YSO catalog while losing some of the purity. This outcome is not entirely unexpected. The overlap between YSOs and galaxies can be substantial across nearly every doublet of filters. Greater performance in classifying one often leads to worse worse performance in classifying the other. The best set of filters is that which can minimize the color-color space covered by both classes at the same time. With our chosen set of filters, we gain a net of 18 percentage points of recall compared to the Spitzer and 2MASS analogs. The brown dwarf class, which is either easy or rather difficult to distinguish based on filter choices, has improved from 71\% recovered to 90\% recovered. Although SESHAT is capable of identifying white dwarfs, we ignore that class as they are unlikely to be found in star forming regions.

\subsubsection{F2550W Necessity}
F2550W is the longest wavelength bandpass available on the JWST. It does, however, suffer from notable draw-backs, namely a wider point-spread function, saturating more quickly from bright nebulosity, and requiring longer integration times to reach the same depth as lower wavelength bandpasses \citep[see, e.g,][]{Glasse2015} These factors combine to make F2550W a generally less desirable choice for observations. Here, we explore the necessity of F2550W in comparison to F2100W, the next highest bandpass. 

In Table~\ref{tab:bestcolors}, F2550W appears seven times, compared to only three appearances for F2100W. To determine this impact quantitatively, we use the six filters from the best filter set excluding F2100W and F2550W, and test this set with each separately, and compare these results together. These results are shown in Table~\ref{tab:f2550w}. In general, the classification tends to be marginally stronger when F2550W is included compared to F2100W, with 5\% higher recovery of YSOs and 3\% higher recovery of brown dwarfs, though a corresponding 5\% drop in galaxy recovery. Depending on the expected prevalence of galaxies in one's observation, F2100W may be yet preferred to mitigate the aforementioned grievances with F2550W.

\begin{deluxetable}{lcccc}
    \tablecaption{Performance when F2550W is used vs F2100W. Control set:  F162M, F182M, F360M, F410M, F1500W, F1800W, F2100W, F2550W. F2550W set:  F162M, F182M, F360M, F410M, F1500W, F1800W, F2550W. F2100W set:  F162M, F182M, F360M, F410M, F1500W, F1800W, F2100W. In all cases, the final recall is the average over ten trials, with a standard deviation of $\leq 0.01$.
    \label{tab:f2550w}}
\tablehead{\colhead{Set} & \colhead{YSO} & \colhead{Field Star}& \colhead{Brown Dwarf} & \colhead{Galaxy}\\ 
& \colhead{Recall} & \colhead{Recall}& \colhead{Recall} & \colhead{Recall}}
    \startdata
    Control & 0.90 & 0.96 & 0.87 & 0.87 \\
    F2550W & 0.89 & 0.96 & 0.85 & 0.82 \\
    F2100W & 0.84 & 0.96 & 0.82 & 0.87 \\
    \enddata
\end{deluxetable}

\subsection{Minimum Filter Set}

\begin{figure}
    \centering
    \includegraphics[width=\linewidth]{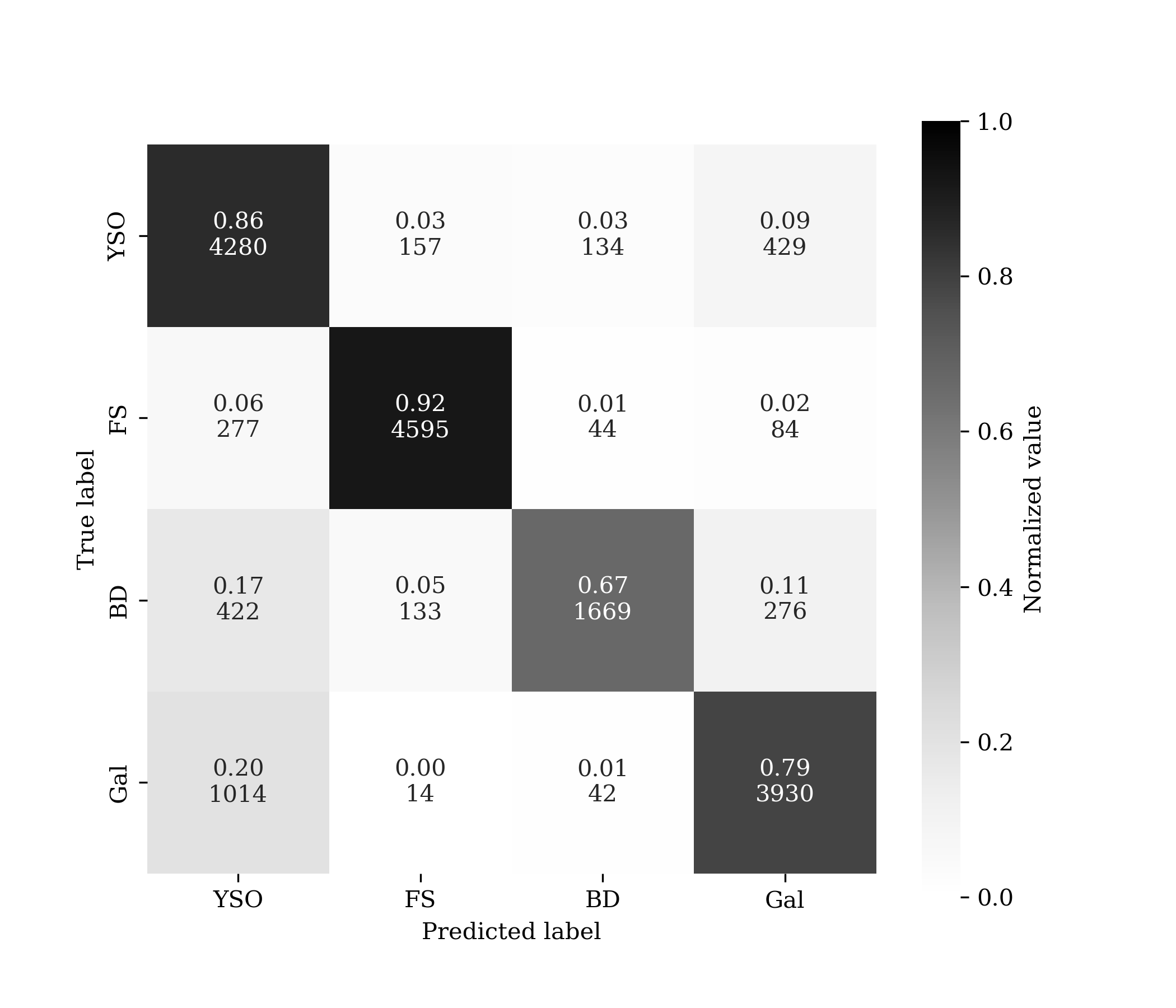}
    \caption{The confusion matrix for the minimum set of possible filters: F182M, F410M, F560W, and F1000W.}
    \label{fig:min-set}
\end{figure}

We further test the results of taking only two MIRI filters, and one short wavelength and one long wavelength NIRCam filter each from our final set. This choice is motivated by a desire to retain our ability to eliminate degeneracy for YSOs, and the fact that using two MIRI filters rather than one greatly improves the score. We find that the minimum best set of filters is: F182M, F410M, F560W, and F1000W. The resulting confusion matrix is shown in Figure~\ref{fig:min-set}. Notably, this set does not include any of the longest wavelength MIRI data. We tested the benefit of using F1000W versus F2100W to determine if this shorter wavelength was indeed the most powerful: the recall of YSOs dropped from an average of 82\% to only 61\%. This is likely due to F1000W containing the silicate absorption feature combined with evidence for a rising spectrum, features distinctive of YSOs \citep[see, e.g., the discussion in][]{Peltonen2026}.

Comparing the performance of our best set of four filters (Figure~\ref{fig:min-set}) to that of our best set of eight (Figure~\ref{fig:best-filt-seshat}), we find worse recovery by 4-9 percentage points for YSOs, field stars, and galaxies, and 23 percentage points for brown dwarfs, whose domain in color space is most easily picked out with two short wavelength filters. 
Conversely, even though we use only half of the number of filters used in the Spitzer analogs, because we are choosing filters specifically for their ability to recover and distinguish YSOs from other objects, we retrieve 20\% more YSOs than with the Spitzer and 2MASS analogs, with the trade-off of a higher contamination rate by both brown dwarfs (5\% more brown dwarfs misclassified as YSOs) and galaxies (16\% more galaxies misclassified as YSOs).

The contamination by galaxies in star-forming regions can be further mitigated using morphological considerations to remove non-point sources. Meanwhile, brown dwarfs are less frequent and thus it is anticipated that contamination by these objects will not significantly affect YSO studies, though it will affect brown dwarf studies using those data. Thus, using this minimum set of filters may be worth the higher contamination rate because other filters could be chosen to advance one's other science goals.

\section{Conclusions}\label{sec:concl}

We analyze the full set of JWST medium and wide filters to deduce the most beneficial filters for the identification of YSOs, whilst maximizing recovery of the brown dwarf, field star, and galaxy classes. We compare this optimal set to a set of filters roughly similar to those on board 2MASS and Spitzer as a comparison of the benefit of using filters chosen specifically for YSO detection. We used the SHAP Python package to explore the relative influence and unique impact of each color combination, and eliminate redundant colors (and filters) while maximizing correct classification of sources.

We determine the eight best filters for providing the most accurate classification of YSOs, brown dwarfs, field stars, and galaxies. 
These are: F162M, F182M, F360M, F410M, F1500W, F1800W,
F2100W, and F2550W. 
A minimum set of four filters is also determined: F182M, F410M, F560W, and F1000W. Despite having half as much data available as in the Spitzer and 2MASS analogs, this minimum JWST filter set still outperforms the other set.

\begin{acknowledgements}
The authors thank the anonymous referee for their helpful feedback. BLC acknowledges the support of an NSERC Doctoral Award held at the University of Victoria.
HK acknowledges support from her NSERC Discovery Grant.
The authors thank James Di Francesco for his helpful comments.
This work was carried out at the University of Victoria, on the unceded lands of the Songhees and Esquimalt peoples, whom we respectfully acknowledge. 
We acknowledge as well the resources of the NASA ADS service. This research was enabled in part by support provided by BC DRI Group (https://mint.westdri.ca) and the Digital Research Alliance of Canada (https://alliancecan.ca).
\end{acknowledgements}

\software{
SHAP \citep[version 0.48.0,][]{Lundberg2019},
SESHAT \citep[version 0.1.11,][]{SESHAT,Crompvoets2026a}
}

\bibliography{main,2024bib,2026bib}{}
\bibliographystyle{aasjournal}

\end{document}